\documentclass[twocolumn]{aastex702}

\let\oldAA\AA
\renewcommand{\AA}{\text{\normalfont\oldAA}}
\usepackage{slantsc}
\usepackage{ulem}
\usepackage{scalerel}
\usepackage{enumitem}

\usepackage{float}
\usepackage{booktabs} 
\usepackage[flushleft]{threeparttable}
\usepackage{CJK}
\usepackage{CJK}
\usepackage{soul}

\begin{document}
\begin{CJK*}{UTF8}{gbsn}

\title{The Formation and Quenching of Bulge-Prominent Disk Galaxies in IllustrisTNG}

\correspondingauthor{Min Bao, Qiusheng Gu}

\author[0009-0002-5336-5962]{Jiantong Cui}
\affiliation{School of Astronomy and Space Science, Nanjing University, Nanjing 210093, People's Republic of China}
\affiliation{Key Laboratory of Modern Astronomy and Astrophysics (Nanjing), Ministry of Education, Nanjing 210093, People's Republic of China}
\email{jiantong_cui@smail.nju.edu.cn}

\author[0009-0005-9342-9125]{Min Bao}
\affiliation{School of Physics and Technology, Nanjing Normal University, Nanjing 210023, China}
\email[show]{mbao@nnu.edu.cn}

\author[0000-0002-3890-3729]{Qiusheng Gu}
\affiliation{School of Astronomy and Space Science, Nanjing University, Nanjing 210093, People's Republic of China}
\affiliation{Key Laboratory of Modern Astronomy and Astrophysics (Nanjing), Ministry of Education, Nanjing 210093, People's Republic of China}
\email[show]{qsgu@nju.edu.cn}

\author[0000-0002-9788-2577]{Lan Wang}
\affiliation{National Astronomical Observatories, Chinese Academy of Sciences, Beijing 100101, China}
\affiliation{School of Astronomy and Space Science, University of Chinese Academy of Sciences, Beijing 100049, China}
\email{wanglan@bao.ac.cn}

\author[0000-0003-4708-3344]{Guangquan Zeng}
\affiliation{Department of Physics, The Chinese University of Hong Kong, Sha Tin, N.T., Hong Kong, China}
\email{guangquanzeng@cuhk.edu.hk}



\begin{abstract}

We investigate the formation and quenching histories of massive quenched bulge-prominent disk galaxies (BPDs) using the IllustrisTNG TNG100-1 simulation. By characterizing stellar kinematics separately within and beyond the present-day stellar half-mass radius, we identify 117 BPDs at $z=0$ and construct mass-matched samples of pure-disk and spheroidal galaxies for comparison. By tracing their stellar mass assembly and merger histories, we identify three main evolutionary pathways leading to BPD formation: major mergers (53 galaxies), minor/mini mergers (34 galaxies), and secular evolution (30 galaxies), respectively. The merger-driven pathways are generally associated with mergers characterized by relatively high cold-gas fraction, a higher incidence of retrograde orbits, and smaller collision angles. Major mergers drive rapid bulge assembly through the mixing of stellar mass, whereas minor/mini mergers contribute relatively little stellar mass but may promote bulge growth by dynamically heating pre-existing stars. In both cases, the outer disk can subsequently develop or regrow. In contrast, secularly evolved BPDs develop their bulges gradually through internal processes while maintaining an extended disk. We further find that the quenching of BPDs is closely associated with the BH kinetic-mode feedback, which is followed by rapid depletion of the central cold-gas reservoir and simultaneous suppression of star formation. The median quenching timescale of BPDs is 0.46 Gyr. The diverse evolutionary histories of simulated BPDs are broadly consistent with observational features of red spiral galaxies and S0 systems, providing insights into the different pathways through which these populations form and quench across the cosmic time.

\end{abstract}



\section{Introduction} \label{sec:intro}

The advent of large-scale galaxy surveys, such as the Sloan Digital Sky Survey \citep[SDSS][]{York_2000}, has enabled statistical studies of galaxy populations over a wide range of properties. One of the most prominent findings is the bimodal distribution of galaxies in the color--mass diagram, with two distinct populations commonly referred to as the blue cloud and the red sequence \citep[e.g.,][]{Strateva_2001,Baldry_2004,Baldry_2006}. 

The two populations are associated with different evolutionary pathways and star formation histories (SFHs). \citet{Schawinski_2014} showed that, when galaxies are divided by morphology, most early-type galaxies lie on the red sequence, with only a small fraction extending into the blue cloud, consistent with rapid morphological transformation and quenching. In contrast, late-type galaxies exhibit a continuous, unimodal distribution from the blue cloud to the red sequence, suggesting a more gradual decline in star formation while largely retaining their disk morphologies.

In the standard picture of galaxy formation, gas gradually cools and accretes toward the center of a dark matter halo while approximately conserving its angular momentum, eventually forming a rotationally supported disk \citep{Fall_1980,Mo_1998}. In contrast, the formation of elliptical galaxies is often associated with merger events, particularly major mergers between disk galaxies, which can destroy pre-existing disk structures through violent relaxation and form spheroidal remnants \citep{Toomre_1977,Naab_2017}.

The morphological evolution of galaxies is closely connected to the evolution of their gas reservoir, as gas inflow, potentially driven by gravitational torques or galaxy interactions and mergers, can transport gas toward the central regions and fuel accretion onto the central supermassive black hole (SMBH) \citep[e.g.,][]{Hopkins_2010}. Depending on the accretion state of the SMBH, feedback can either inject thermal energy into the surrounding gas or drive kinetic outflows that heat and expel the circumgalactic medium and suppress gas cooling \citep[e.g.,][]{Hopkins_2008,Weinberger_2018}.  Through these processes, AGN feedback can contribute to the suppression of star formation and the transition of galaxies from the blue cloud to the red sequence, particularly in massive galaxies. The close association between galaxy color and morphology suggests that the processes responsible for star formation quenching are also connected to the structural evolution of galaxies. In particular, the connection between the growth of central bulges and SMBHs is reflected in the observed correlation between galaxy bulge mass and SMBH mass \citep[e.g.,][]{Magorrian_1998,Kormendy_2013}.

However, the discovery of red spiral galaxies \citep[e.g.,][]{Dressler_1999,Poggianti_1999,Goto_2003} has challenged the simple correspondence between galaxy color and morphology. \citet{Masters_2010} found that environment alone cannot fully explain the quenching of red spirals. 
\citet{Bundy_2010} found that red spirals tend to exhibit more centrally concentrated light distributions. \citet{Guo_2020} further showed that massive red spirals tend to host more massive bulges and have higher bulge-to-total stellar mass ratios ($B/T$) than their blue counterparts. Although optically selected red spirals span a wide range of $B/T$, more than half of the massive red spirals in \citet{Cui_2024} have $B/T>0.5$. This trend is particularly pronounced among red spirals selected using the NUV$-r$ color, which are more representative of fully quenched systems than optically selected red spirals \citep{Zhou_2021,Wang_2022,Cui_2024,Guo_2026}. In particular, all NUV$-r$-selected red spirals in the sample of \citet{Cui_2024} have $B/T>0.5$.

In addition to their prominent bulges, massive red spirals exhibit old stellar populations and elevated $\mathrm{Mg}b/\langle\mathrm{Fe}\rangle$ ratios, suggesting relatively short star formation timescales \citep{Hao_2019,Guo_2020,Zhou_2021,Cui_2024}. Together, these properties suggest that a substantial fraction of massive red spirals are not simply faded blue spirals but may have followed distinct evolutionary pathways closely associated with the assembly of their bulges.

The broad distribution of $B/T$ among observed red spirals suggests diverse evolution histories, ranging from disk-dominated systems similar to those investigated in previous simulations \citep[e.g.,][]{Zeng_2021} to disk galaxies with prominent bulges. Motivated by the large bulge mass fractions observed in a substantial fraction of massive red spirals, particularly those selected using the NUV$-r$ color, we focus on quenched disk galaxies with prominent bulges, hereafter referred to as bulge-prominent disk galaxies (BPDs).

Massive red spirals exhibit lower $V/\sigma$ than blue spirals, with even lower values found among NUV$-r$-selected red spirals \citep{Cui_2024}, consistent with their larger contributions from dynamically hot stellar components. In cosmological hydrodynamical simulations, stellar kinematics provide a physically motivated means of distinguishing bulge and disk components without the uncertainties associated with synthetic optical morphologies. We therefore use the IllustrisTNG simulations \citep[e.g.,][]{Marinacci_2018,Naiman_2018,Nelson_2018,Pillepich_2018a,Springel_2018} to identify BPDs based on their stellar kinematics, treating them as potential kinematic analogs of the bulge-prominent subset of observed red spiral galaxies. By tracing their evolutionary histories throughout cosmic time, we aim to investigate how these galaxies establish their present-day morphological structures and how their star formation is quenched.

The paper is organized as follows. In Section \ref{sec:data}, we introduce the IllustrisTNG simulations and describe our sample selection criteria. In Section \ref{sec:result}, we investigate the formation of the present-day structures of these galaxies and examine the properties of their merger histories. In Section \ref{sec:discussion}, we explore the physical processes responsible for their quenching. Finally, the conclusions of our main results are presented in Section \ref{sec:conclusions}.

\section{Data and sample} \label{sec:data}

\subsection{TNG100-1 simulation} \label{sec:data_tng}

\begin{figure*}
\includegraphics{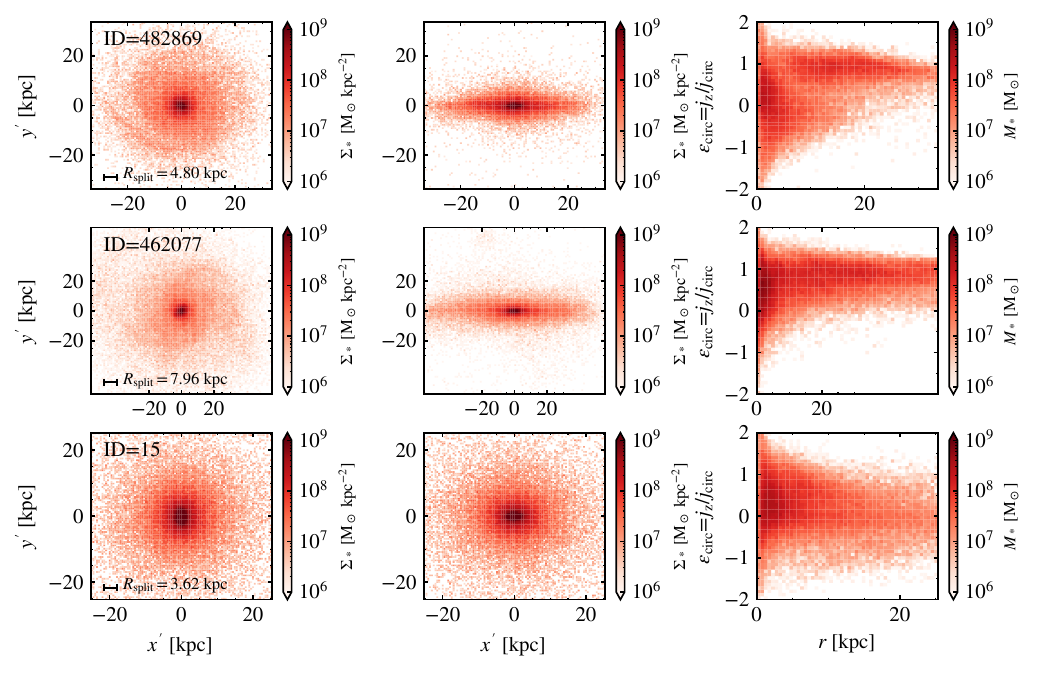}
\caption{Stellar mass density projections and radial distributions of the stellar circularity parameter for representative BPD, pure-disk, and spheroid galaxies, respectively. The left and middle columns show the stellar mass density projections viewed face-on and edge-on, respectively. The right column presents the radial distributions of the stellar circularity parameter, with points color-coded according to stellar mass on a logarithmic scale. The galaxy ID and $R_{\rm split}$ are indicated in the corresponding panels. Both the stellar mass distributions and circularity profiles show that BPDs are dispersion-dominated within $R_{\rm split}$ but rotation-dominated beyond it. In contrast, pure disks are predominantly rotation-dominated throughout the galaxy, whereas spheroids are predominantly dispersion-dominated across their entire radial extent.
\label{fig:example}}
\end{figure*}

IllustrisTNG is a suite of cosmological magnetohydrodynamical simulations performed with the moving-mesh code AREPO \citep{Springel_2010,Pillepich_2018a}. The simulations have been shown to reproduce several key statistical properties of galaxies well, including the bimodal galaxy color distribution \citep{Nelson_2018} and optical morphologies \citep{Rodriguez-Gomez_2019}.

The IllustrisTNG suite consists of three simulation volumes, with comoving box sizes of approximately 50, 100, and 300 Mpc on a side. In this work, we adopt TNG100-1 as a compromise between sample size and numerical resolution. TNG100-1 has a periodic cubic volume with a side length of 110.7 Mpc. The dark matter mass resolution is $7.5\times10^{6}\,$M$_\odot$, while the initial baryonic mass resolution is $1.4\times10^{6}\,$M$_\odot$ \citep{Nelson_2019}.

Below, we briefly describe several aspects of the TNG-100 that are particularly relevant to this work.

\paragraph{Particle properties and their evolution.}
TNG 100-1 provides 100 snapshots, covering the evolution of the simulated volume from 13.624 Gyr ago to $z=0$. Each snapshot contains information on individual particles, including their masses, positions, and velocities, as well as additional properties specific to different particle types, such as the star formation rates of gas cells. In addition, individual particles are assigned unique particle IDs (ParticleIDs), which allow them to be identified across different snapshots and their evolution to be followed. The group catalogs provide supplementary information on the global properties of individual dark matter halos and subhalos at each snapshot \citep{Nelson_2019}.

\paragraph{Merger histories.}
In IllustrisTNG, galaxies reside in halos and subhalos. Halos are identified using the Friends-of-Friends (FoF) algorithm \citep{Davis_1985}, while gravitationally bound subhalos within each FoF halo are identified using the SUBFIND algorithm \citep{Springel_2001,Dolag_2009}. 

The formation and merger histories of galaxies are reconstructed using the SubLink merger trees, which link subhalos across different snapshots \citep{Rodriguez-Gomez_2015}. For a given subhalo at a particular snapshot, SubLink identifies its progenitors and descendants in the preceding and following snapshots, respectively. Roughly speaking, the main progenitor is the progenitor that shares the largest number of particles with the subhalo, while the descendant is the subhalo that contains the largest number of particles from the original subhalo. By tracing the main progenitor branch backward in time, the evolutionary history of a galaxy can be reconstructed.

In this work, we identify a merger event when two or more distinct subhalos share a common descendant.
During a merger, the stellar mass of a satellite galaxy can be substantially reduced by tidal stripping before its final coalescence with the central galaxy. To account for this effect, we define the stellar mass ratio of the merger as
\begin{equation}
    \mu = \frac{M_{\star,2}}{M_{\star,1}},
\end{equation}
where $M_{\star,2}$ and $M_{\star,1}$ are the maximum past stellar masses in their respective main progenitor branch \citep{Rodriguez-Gomez_2015}. Following this definition, we classify mergers with $\mu > 1/4$ as major mergers and those with $1/10 < \mu \leq 1/4$ as minor mergers, while $\mu \leq 1/10$ represents mini mergers.

\paragraph{SMBH feedback modes.}
In IllustrisTNG, feedback from supermassive black holes (SMBHs) is implemented through two modes, depending on the SMBH accretion rate \citep{Weinberger_2017}. At high accretion rates, feedback energy is injected into the surrounding gas as thermal energy. At low accretion rates, feedback energy is instead injected kinetically through random momentum kicks imparted to nearby gas cells, corresponding to the kinetic mode.

The transition between these two modes is determined by the Eddington ratio,
\begin{equation}
    f_{\rm Edd} \equiv
    \frac{\dot{M}_{\rm Bondi}}{\dot{M}_{\rm Edd}},
\end{equation}
relative to a critical threshold $\chi$, which depends on the SMBH mass:
\begin{equation}
    \chi = \min\left[
    0.002\left(\frac{M_{\rm BH}}{10^8\,M_\odot}\right)^2,
    0.1
    \right].
\end{equation}
where $\dot{M}_{\rm Bondi}$, $\dot{M}_{\rm Edd}$ and $M_{\rm BH}$ are the Bondi accretion rate, Eddington accretion rate, and the SMBH mass, respectively. When $f_{\rm Edd} \geq \chi$, SMBH feedback operates in the thermal (quasar) mode, whereas the kinetic mode is activated when $f_{\rm Edd} < \chi$, and the kinetic mode is therefore favored at higher BH masses.

\subsection{Sample selection} \label{sec:sample}

Following \citet{Walters_2022}, we define the locus of the star-forming main sequence (SFMS), $\mathrm{sSFR}_{\rm SFMS}$, at each snapshot as the median specific star formation rate (sSFR) of subhalos with $M_\star < 10^{10}\,M_\odot$. The green valley (GV) is defined as the region satisfying
\begin{equation}
\log(\mathrm{sSFR}_{\rm SFMS}) - 2.7
< \log(\mathrm{sSFR})
< \log(\mathrm{sSFR}_{\rm SFMS}) - 0.7.
\end{equation}
Accordingly, galaxies with $\log(\mathrm{sSFR}) < \log(\mathrm{sSFR}_{\rm SFMS}) - 2.7$ are classified as quenched. The quenching timescale is defined as the time interval between the beginning and the end of a galaxy's passage through the green valley. In this work, we select quenched galaxies that lie below the green valley at $z=0$.

Observationally, NUV$-r$-selected red spiral galaxies have been found to exhibit bulge-to-total stellar mass ratios ($B/T$) greater than 0.5 \citep{Cui_2024}, indicating that they possess prominent bulges despite retaining their disk structures. To identify their analogues in the TNG simulations, we therefore focus on disk galaxies with prominent bulge components.

The kinematic structures of simulated galaxies are characterized using the stellar circularity parameter \citep[e.g.,][]{Scannapieco_2009}. For a stellar particle with specific angular momentum $j_z$ along the galaxy's rotation axis, its circularity is defined as
\begin{equation}
    \epsilon = \frac{j_z}{j_{\rm circ}},
\end{equation}
where $j_{\rm circ}$ is the specific angular momentum of a circular orbit, calculated from the gravitational potential at the corresponding radius. We further introduce a parameter $f_\epsilon$, defined as twice the fraction of stellar mass with $\epsilon < 0$:
\begin{equation}
    f_\epsilon = 2 \frac{M_\star(\epsilon < 0)}{M_{\star,\rm total}}.
\end{equation}
where $M_\star(\epsilon < 0)$ is the total stellar mass of particles with negative $\epsilon$, and $M_{\star,\rm total}$ is the total stellar mass of the region under consideration. 
Assuming that the circularity distribution of the dispersion-dominated stellar component is approximately symmetric about $\epsilon=0$ \citep[e.g.,][]{Abadi_2003,Tacchella_2019}, this parameter serves as a proxy for the fraction of stellar mass in dispersion-dominated components. Therefore, a lower value of $f_\epsilon$ indicates a more rotation-dominated stellar component.

To identify galaxies with both prominent bulges and extended disks, we separately characterize the kinematics of their inner and outer stellar components within and outside a splitting radius $R_{\rm split}$. We adopt the stellar half-mass radius at $z=0$, $r_{1/2,0}$, as the splitting radius (i.e., $R_{\rm split}=r_{1/2,0}$). Accordingly, we define $f_{\epsilon,\rm in}$ and $f_{\epsilon,\rm out}$ as the values of $f_\epsilon$ measured within and outside $R_{\rm split}$, respectively.

Since we primarily focus on massive quenched galaxies, we restrict our sample to galaxies with $M_\star(<2r_{1/2,0}) > 10^{10.5}\,M_\odot$ and sSFRs below the green valley at $z=0$. Based on their inner and outer kinematic properties, we classify the galaxies into three categories. Galaxies with $f_{\epsilon,\rm in} > 0.4$ and $f_{\epsilon,\rm out} < 0.25$ are identified as bulge-prominent disks, hereafter referred to as BPDs. Galaxies with $f_{\epsilon,\rm in} < 0.4$ and $f_{\epsilon,\rm out} < 0.25$ are classified as pure-disk galaxies, while those with $f_{\epsilon,\rm in} > 0.4$ and $f_{\epsilon,\rm out} > 0.25$ are classified as spheroidal galaxies.
The adopted thresholds are motivated in part by previous studies of kinematically selected massive disk galaxies in IllustrisTNG \citep[e.g.,][]{Zeng_2021}. However, since we characterize the inner and outer stellar components separately, we empirically determine our thresholds by examining the projected stellar mass density maps and radial distributions of stellar circularities, while retaining a sufficiently large sample for statistical analysis.

Following these selection criteria, we identify 117 BPDs at $z=0$. We additionally select equal-sized samples of pure-disk galaxies and spheroidal galaxies as control samples, matching their stellar masses to those of the BPDs within $\Delta \log M_\star < 0.2$ dex.

The projected stellar mass density maps and radial distributions of the stellar circularity parameter for representative galaxies from these three categories are shown in Figure \ref{fig:example}. As expected from our selection criteria, BPDs exhibit distinct kinematic properties in their inner and outer regions, with the inner stellar component being more dispersion-dominated and the outer component being dominated by ordered rotation.

\section{Results} \label{sec:result}
\subsection{Morphological evolution} \label{sec:morphology evolution}

\begin{figure*}
\includegraphics{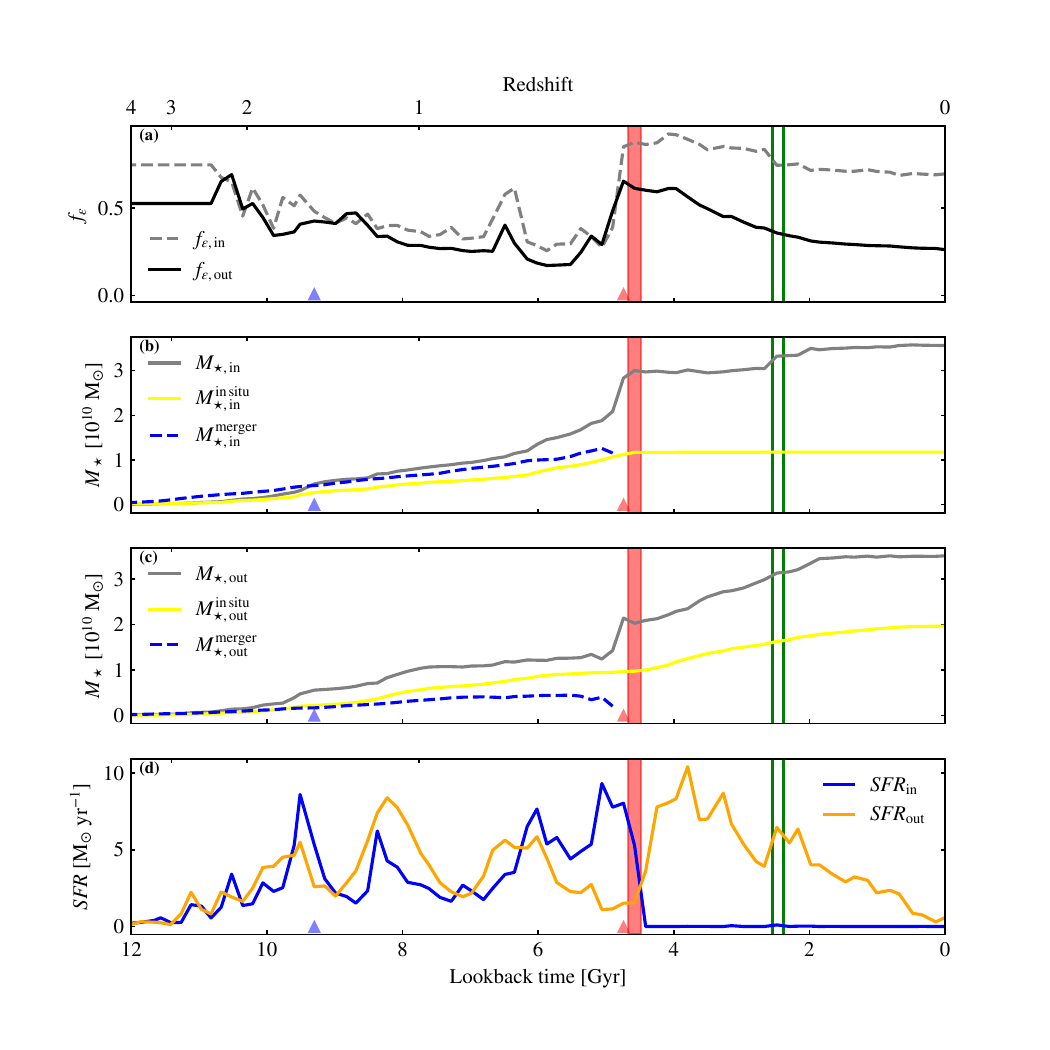}
\caption{Example of the morphological evolution of a BPD driven by a major merger. Panels (a)--(d) show the evolution of $f_\epsilon$, the stellar mass inside and outside $R_{\rm split}$, and the star formation rate (SFR). Red and blue triangles mark major and minor merger events, respectively. The red vertical solid line marks the transition of BH feedback to the kinetic mode, while the green vertical solid lines mark the beginning and end of the galaxy's passage through the green valley. The gray dashed and black solid curves trace $f_{\epsilon,\mathrm{in}}$ and $f_{\epsilon,\mathrm{out}}$, respectively. The total stellar mass is represented by the gray solid line, the in-situ formed stellar mass by the yellow solid line, and the stellar mass accreted through mergers by the blue dashed line. The SFR profiles are plotted in blue and orange for the regions inside and outside $R_{\rm split}$, respectively. The most recent major merger appears to have played a key role in bulge formation and contributed substantially to its stellar mass, whereas the disk is gradually assembled at later times.
\label{fig:morph1}}
\end{figure*}

\begin{figure*}
\includegraphics{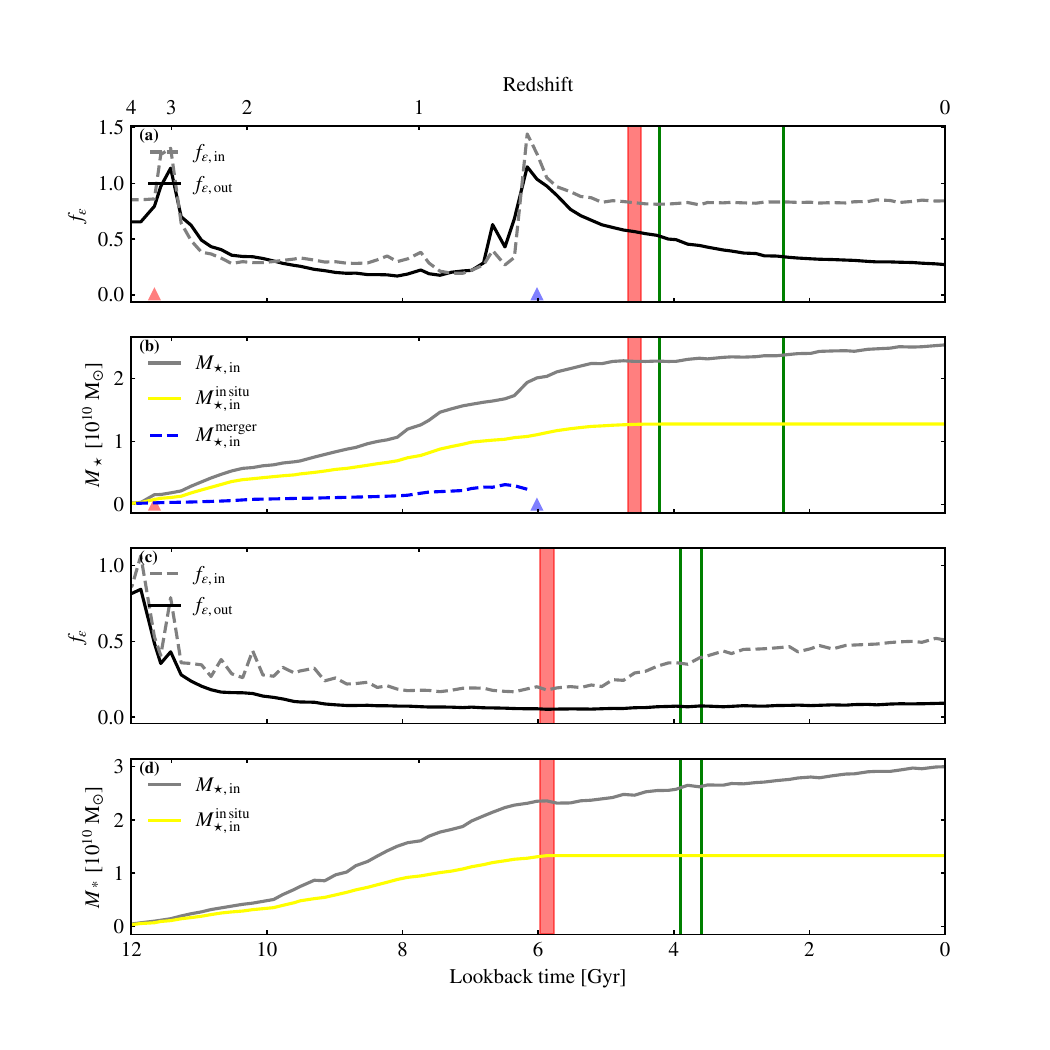}
\caption{Examples of the morphological evolution of minor-merger-driven and secularly evolved BPDs. Panels (a) and (b) show the evolution of $f_\epsilon$ and the stellar mass within $R_{\rm split}$ for minor-merger-driven BPDs, while panels (c) and (d) show the corresponding evolutionary histories of secularly evolved BPDs. Red and blue triangles mark major and minor merger events. The red vertical solid line indicates the transition of BH feedback to the kinetic mode, and the green vertical solid lines mark the beginning and end of the galaxy's passage through the green valley. The gray dashed curve traces $f_{\epsilon,\mathrm{in}}$, whereas the black solid curve traces $f_{\epsilon,\mathrm{out}}$. The total stellar mass, in-situ formed stellar mass, and stellar mass accreted through mergers are indicated by the gray solid, yellow solid, and blue dashed lines, respectively. Minor-merger-induced perturbations appear to promote bulge formation, whereas the bulges of secularly evolved BPDs build up gradually over longer timescales.
\label{fig:morph2}}
\end{figure*}

To investigate the evolutionary pathways leading to the present-day kinematic structures of BPDs, we follow the evolution of their stellar components along the main progenitor branch (MPB) of their merger trees. We consider stellar properties separately within and beyond $R_{\rm split}$. We have tested both a fixed splitting radius and a snapshot-dependent stellar half-mass radius and find that the resulting evolutionary trends in stellar kinematics are broadly similar. However, a snapshot-dependent splitting radius introduces an additional variation in the measured properties due to the evolution of the radial boundary itself. We therefore adopt a fixed $R_{\rm split}=r_{1/2,0}$ throughout our analysis when tracing the evolution of various physical quantities.

At each snapshot along the MPB, we track the following quantities:

\begin{enumerate}[label=(\arabic*)]

    \item \textbf{$f_{\epsilon,\rm in}$ and $f_{\epsilon,\rm out}$:} The fractions of stellar mass in dispersion-dominated kinematic components within and beyond $R_{\rm split}$, respectively.

    \item \textbf{$M_{\star,\rm in}$ and $M_{\star,\rm out}$:} The total stellar masses enclosed within and located beyond $R_{\rm split}$, respectively.

    \item \textbf{In-situ contributions:} $M_{\star,\rm in}^{\rm in\,situ}$ and $M_{\star,\rm out}^{\rm in\,situ}$ denote the masses of stars that formed in situ within the main progenitor, respectively. At each snapshot, we select the stellar particles belonging to the corresponding present-day population that formed within a roughly 0.1 Gyr time window centered on the snapshot time and were located within 2 $R_{\rm split}$ of the main progenitor. The boundaries of the time window are set at the midpoints between the current snapshot and its two adjacent snapshots. We then sum the masses of these particles to estimate the in-situ contributions to the two populations.

    \item \textbf{$M_{\star,\rm in}^{\rm merger}$ and $M_{\star,\rm out}^{\rm merger}$:} The stellar mass contributed by all the merger galaxies, identified as the next progenitors of the main (first) progenitors in the SubLink merger tree.

    \item \textbf{$t_{\rm kinetic}$, $t_{\rm start}$, $t_{\rm end}$, and $t_{\rm merger}$:} Key epochs in the evolutionary histories of the galaxies. These include the snapshot at which SMBH feedback switches from the thermal to the kinetic mode, the beginning and end of the transition through the green valley, and the snapshots of merger events. We record major, minor, and mini merger events, considering only those with stellar mass ratios $\mu>1/30$.

    \item \textbf{$SFR_{\rm in}$ and $SFR_{\rm out}$:} The star formation rates (SFRs) measured within and beyond $R_{\rm split}$, respectively.

\end{enumerate}

Based on the combined evolution of these quantities, we identify three main evolutionary pathways leading to the present-day kinematic structures of BPDs.
Of the 117 BPDs in our sample, 53 are formed through major mergers, 34 through minor/mini mergers, while the remaining 30 are primarily shaped by secular evolution.

\subsubsection{Major merger-driven formation of BPDs}

Under this pathway, the bulge is primarily formed through the merger of two galaxies, while the disk continues to form stars and gradually develops or recovers ordered rotational kinematics. Panels (a)--(d) of Figure \ref{fig:morph1} show the morphological evolution of a representative BPD formed through a major merger, together with its mass assembly and star formation histories. The red triangle marks the occurrence of a major merger, while the blue triangles indicate minor merger events. The vertical red and green lines represent the kinetic feedback onset time and the transition of the galaxy through the green valley. The gray dashed line and black solid line show the evolution of $f_{\rm \epsilon,in}$ and $f_{\rm \epsilon,out}$, respectively. The total stellar mass, in-situ formed stellar mass, and merger-accreted stellar mass are represented by the solid gray, solid yellow, and dashed blue lines, respectively. The star formation rates (SFRs) in the inner and outer regions are shown by the blue and orange solid lines in the last panel, respectively.

We find that the major merger event and the sharp increase in the galaxy's $f_{\rm \epsilon,in}$ occur nearly simultaneously, at approximately 5 Gyr ago. Before the merger, the inner and outer stellar components exhibit similarly low values of \(f_{\rm circ}\) (around 0.3), indicating that the galaxy is predominantly rotation-supported and has not yet developed a prominent bulge. Following the merger, both quantities increase rapidly, reaching approximately 0.9 for $f_{\rm \epsilon,in}$ and 0.7 for $f_{\rm \epsilon,out}$ within less than 0.5 Gyr. Subsequently, $f_{\rm \epsilon,in}$ remains relatively high, settling at around 0.7 by $z=0$, whereas $f_{\rm \epsilon,out}$ exhibits a clear decline, reaching approximately 0.25 at $z=0$.

The merger-induced dynamical disturbance may initially drive both stellar components toward more dispersion-dominated kinematics. During the subsequent evolution, the outer stellar population gradually becomes more rotationally supported, due to the continued star formation. To better understand the subsequent decline in $f_{\epsilon,\rm out}$, we separately examine the kinematic evolution of outer stars formed before and after the merger. For the pre-existing stellar population, $f_{\epsilon,\rm out}$ remains relatively high after the merger, decreasing only to approximately 0.5 by $z=0$. In contrast, stars formed after the merger maintain $f_{\epsilon,\rm out}$ values close to zero throughout the subsequent evolution, indicating that they predominantly co-rotate with the galaxy. This suggests that the decline in $f_{\epsilon,\rm out}$ of the entire outer stellar component is primarily driven by the buildup of newly formed stars. The persistently high $f_{\epsilon,\rm in}$ may reflect the lasting effects of merger-induced dynamical heating and stellar mixing.

The inner stellar mass, $M_{\star,\rm in}$, is primarily composed of two components: stars formed in situ and stars accreted from the merging galaxy. Before approximately 5 Gyr ago, $M_{\star,\rm in}^{\rm in\,situ}$ (yellow line) closely tracks $M_{\star,\rm in}$ (gray line) , indicating that most stars belonging to the present-day inner-selected population are formed in-situ before the merger. 
We find that the sharp increase in the inner stellar mass around 5 Gyr ago is primarily driven by the accretion of stellar mass from the merging galaxy. Following the merger, $M_{\star,\rm in}^{\rm in\,situ}$ flattens, indicating that star formation within $R_{\rm split}$ effectively ceases. The resulting $M_{\star,\rm in}$ is therefore mainly assembled from two components: in-situ formed bulge stars ($M_{\star,\rm in}^{\rm in\,situ}$) and ex-situ stars accreted from the companion galaxy ($M_{\star,\rm in}^{\rm merger}$). This indicates that the merger itself is the primary driver of bulge formation in this pathway. In contrast, the merging galaxy contributes relatively little to the disk mass, while star formation in the disk continues after the merger, as shown by both the growing curve of $M_{\star,\rm out}^{\rm in\,situ}$ and non-zero $SFR_{\rm out}$, potentially contributing to the subsequent decline in the disk circularity parameter.
The subsequent development of a rotation-dominated outer component is consistent with earlier hydrodynamical simulations showing that stellar disks can reform following major mergers, provided that sufficient gas remains or is subsequently accreted \citep{Springel_2005,Hopkins_2009}. In particular, simulations tracking the kinematics of different stellar populations have shown that stars formed during mergers tend to constitute a dynamically hotter and thicker component, whereas stars formed after the merger can settle into a cold, rotationally supported thin disk \citep{Brook_2007,Richard_2010}. This is consistent with our finding that $f_\epsilon$ of the pre-existing outer stellar population remains high after the merger, while the subsequent decline in $f_{\epsilon,\rm out}$ is primarily driven by the buildup of newly formed stars.

Among BPDs that have experienced major mergers, nearly all exhibit significant bulge growth around the time of their most recent major merger. Among the 53 galaxies in this sample, 27 major mergers occur at $z<1$, while the remainder take place at $1<z<2$.

\subsubsection{Minor/mini merger-triggered formation of BPDs}

BPDs formed through minor/mini mergers develop their bulges in association with one or more merger events. Panels (a) and (b) of Figure \ref{fig:morph2} show the morphological evolution and mass assembly history of a representative BPD formed through this pathway.

This scenario shares some similarities with the major merger-driven pathway. Although the stellar mass contributed by the merging galaxy is negligible, the sharp increase in $f_{\epsilon}$ coincides with the merger event. This suggests that the perturbation induced by the merger heats the pre-existing stellar component \citep[e.g.,][]{Qu_2011}, thereby promoting bulge growth. 
The evolution of SFRs follows a pattern similar to that in the major-merger formation scenario. Star formation beyond $R_{\rm split}$ often persists longer than that within $R_{\rm split}$, partly explaining the subsequent decline in $f_{\epsilon,\rm out}$
However, not all minor mergers are equally effective in facilitating bulge growth, as discussed in Section \ref{sec:minor_mergers}.

\subsubsection{Secular formation of BPDs}

Galaxies that avoid both major mergers and any sudden increase in $f_{\epsilon}$ exhibit a gradual, monotonic growth in their bulge. Panels (c) and (d) of Figure \ref{fig:morph2} show an example of this secular evolutionary pathway. Unlike the merger-driven scenarios, the $f_{\epsilon}$ does not increase abruptly but instead grows gradually toward its present-day value. This behavior is reminiscent of the observed age--velocity-dispersion relation \citep{Aumer_2016} and is plausibly driven by internal processes. For example, stellar bars can transfer angular momentum to the outer disk and drive gas inflows toward the galactic center, promoting the buildup of a central stellar component \citep[e.g.,][]{Kormendy_2004}. In addition, processes such as scattering by giant molecular clouds and clump migration can dynamically heat pre-existing stars, potentially contributing to the gradual buildup of a dispersion-dominated inner component \citep[e.g.,][]{Bournaud_2007}.

\medskip
Together, these three pathways represent distinct evolutionary pathways through which the present-day BPD population emerges.
In comparison, \citet{Park_2022} found that quiescent elliptical galaxies with the most dispersion-dominated kinematics primarily build up their spheroidal components through mergers, without subsequently recovering a disk-dominated morphology. Other pathways to elliptical galaxy formation include misaligned gas accretion prior to quenching and gradual disk heating after quenching. \citet{Zeng_2021} showed that massive disk galaxies can maintain their disk morphology through a quiet merger history, survive mergers without significant bulge growth, or regain their disk-dominated morphology after a period of substantial bulge growth. For BPDs, nearly all major mergers appear to promote bulge growth, while still allowing subsequent development of an extended disk. This suggests that the properties of major mergers experienced by BPDs differ from those affecting pure-disk and spheroidal galaxies. Furthermore, although BPDs undergo numerous minor and mini mergers, only a fraction of these events contribute significantly to bulge growth.This suggests that the minor/mini mergers experienced by BPDs also exhibit distinct properties, with only certain types of encounters being effective in promoting morphology transition. Therefore, in the following section, we investigate the properties of major and minor/mini mergers that lead to the divergent morphological evolution observed among these galaxy populations.

\subsection{Merger properties}\label{sec:merger}
\subsubsection{Latest major merger}

\begin{figure*}
\includegraphics{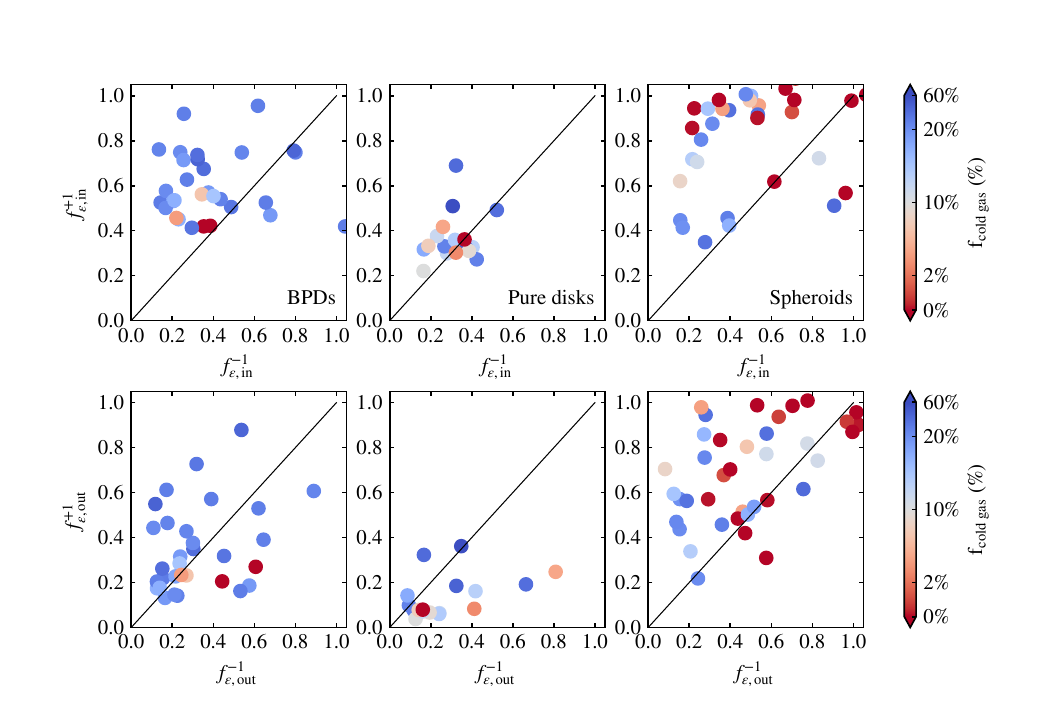}
\caption{The impact of the most recent major merger at $z<2$ on the stellar kinematic structures of BPDs, pure disks, and spheroids. Each point represents an individual major-merger event. The first row compares $f_{\epsilon,\mathrm{in}}$ before and after the merger, with the horizontal and vertical axes showing its values 1 Gyr before and 1 Gyr after the merger, respectively. The solid diagonal line indicates the 1:1 relation: points above the line correspond to an increase in $f_{\epsilon,\mathrm{in}}$ following the merger, whereas those below indicate a decrease. The second row shows the corresponding changes in $f_{\epsilon,\mathrm{out}}$. Points are color-coded according to the cold gas fraction associated with each merger event. Following the merger, BPDs exhibit a pronounced increase in the dispersion-dominated stellar fraction within $R_{\rm split}$, while the change outside $R_{\rm split}$ is much less significant. In contrast, pure disks show little change in their stellar kinematic structures across the galaxy, whereas spheroids exhibit increases in both the inner and outer regions. These trends suggest that the most recent major merger plays an important role in shaping the kinematic structure of BPDs.
\label{fig:merger_gas}}
\end{figure*}

We focus on three properties of the most recent major mergers experienced by BPDs at $z<2$: their cold-gas fractions, orbital configurations, and collision angles. For comparison, we examine the corresponding properties of the most recent major mergers experienced by pure-disk and spheroidal galaxies. The definitions of these properties are as follows:

\noindent\textbf{Cold-gas fraction ($f_{\rm cold\,gas}$).} In IllustrisTNG, gas cells consist of both a cold (neutral) phase and a hot (ionized) phase \citep{Springel_2003}. For gas cells with non-zero star formation rates, the cold-phase mass fraction is typically above 90\%. Since the neutral gas fraction is only available in the 20 full snapshots of TNG100-1, we use the mass of star-forming gas as a proxy for the cold-gas mass.

We define the merger cold-gas fraction as the ratio of the total star-forming gas mass of the two progenitors to their combined total baryonic mass. To account for tidal mass loss during the merger process, we evaluate the gas and stellar masses of both progenitors at the snapshot corresponding to their maximum past mass.

\noindent\textbf{Orbital configuration.} The orbital configuration describes the relative orientation of the angular momentum of the satellite galaxy and that of the merger orbit with respect to the angular momentum of the main progenitor.

Following \citet{Martin_2018}, we quantify this using the sign of the external angular momentum of the merger:
\begin{equation}
L_{\rm ext} = \left|\mathbf{L}_{\rm sat}\right| \cos\left(\theta_{\mathbf{L}_{\rm main},\mathbf{L}_{\rm sat}}\right) + \left|\mathbf{L}_{\rm orb}\right| \cos\left(\theta_{\mathbf{L}_{\rm main},\mathbf{L}_{\rm orb}}\right),
\end{equation}
where $\mathbf{L}_{\rm main}$ and $\mathbf{L}_{\rm sat}$ are the angular momentum vectors of the main progenitor and satellite galaxy, respectively, and $\mathbf{L}_{\rm orb}$ is the orbital angular momentum of the merger, defined as $\mathbf{L}_{\rm orb}=M_{\rm sat}(\mathbf{r}\times\mathbf{v})$, where $\mathbf{r}$ and $\mathbf{v}$ are the relative position and velocity vectors of the satellite with respect to the main progenitor. The angles $\theta_{\mathbf{L}_{\rm main},\mathbf{L}_{\rm sat}}$ and $\theta_{\mathbf{L}_{\rm main},\mathbf{L}_{\rm orb}}$ denote the angles between the corresponding angular momentum vectors.

We evaluate $L_{\rm ext}$ at 1 Gyr before the final coalescence. A positive value ($L_{\rm ext}>0$) indicates a prograde merger, in which the combined contribution from the satellite spin and orbital angular momentum is aligned with the rotation of the main progenitor, whereas a negative value ($L_{\rm ext}<0$) indicates a retrograde merger. Previous studies have found that stellar disks tend to survive more effectively in prograde mergers than in retrograde mergers \citep{Hopkins_2009,Martin_2018}.

\noindent\textbf{Collision angle ($\bar{\theta}$).} The collision angle characterizes the trajectory along which the two progenitor galaxies approach each other.

Following \citet{Zeng_2021}, we quantify it using the time-averaged angle between the relative position-vector and velocity-vectors of the two merger galaxies over the 1 Gyr period before final coalescence:
\begin{equation}
\bar{\theta}=\frac{1}{N}\sum_{i=1}^{N}\theta_i,
\end{equation}
where $\theta_i$ is the collision angle measured at each snapshot and $N$ is the number of snapshots within this time interval.

A small collision angle ($\bar\theta\approx 0^\circ$) corresponds to a nearly head-on trajectory, in which the satellite moves almost directly toward the main progenitor, whereas a large angle ($\bar\theta\approx 90^\circ$) indicates a more tangential, nearly circular orbital motion. 
Previous studies have shown that different merger orbit types can lead to substantially different remnant morphologies, with spiral-in orbits generally favoring the survival or formation of stellar disks and head-on collisions promoting the formation of dispersion-dominated components \citep{Zeng_2021,Zeng_2026,Wu_2025,Pu_2026}. Using random forest regression, \citet{Zeng_2026} further identified the collision angle as the most important predictor of post-merger morphology in major mergers across a wide range of galaxy masses. \citet{Xie_2026} showed that incorporating the effects of merger orbits and gas fractions on bulge formation into the semi-analytic model improves its ability to reproduce the observed $B/T$ distribution.

To illustrate the impact of the latest major mergers on the kinematic structures of BPDs, Figure \ref{fig:merger_gas} compares the $f_{\rm \epsilon,in}$ and $f_{\rm \epsilon,out}$ measured 1 Gyr before and after the most recent major merger for each galaxy. Pure-disk and spheroidal galaxies are included as comparison samples.
Each data point represents the most recent major merger of an individual galaxy and is color-coded by the merger cold-gas fraction ($f_{\rm gas,cold}$), with bluer colors indicating more gas-rich mergers. The upper and lower panels show the evolution of $f_{\rm \epsilon,in}$ and $f_{\rm \epsilon,out}$, respectively. The $x$- and $y$-axes represent the values measured 1 Gyr before and after the merger, respectively. The solid blue line indicates the 1:1 relation; points above and below this line therefore correspond to increases and decreases in $f_{\rm circ}$ following the merger.

For BPDs, most points lie above the 1:1 relation for $f_{\epsilon,\rm in}$, indicating that the inner stellar components become more dispersion-dominated following the last major merger. This provides a clear kinematic signature of merger-driven bulge growth.
In contrast, the points are distributed approximately symmetrically around the 1:1 relation for $f_{\rm \epsilon,out}$, suggesting no systematic increase in the dispersion-dominated fraction of the outer stellar components. This is consistent with our previous finding that, although the outer stellar components may be temporarily disturbed during mergers, it subsequently becomes increasingly rotation-dominated through the buildup of newly formed stars on rotationally supported orbits.

By comparison, pure-disk galaxies show no apparent increase in $f_{\rm circ}$ in either the inner or outer regions following their last major mergers, suggesting that these mergers are not conducive to prominent bulge growth. Conversely, spheroidal galaxies exhibit both increased $f_{\rm \epsilon,in}$ and $f_{\rm \epsilon,out}$, consistent with the disruption of their pre-existing disk structures during major mergers.

\begin{figure*}
\includegraphics{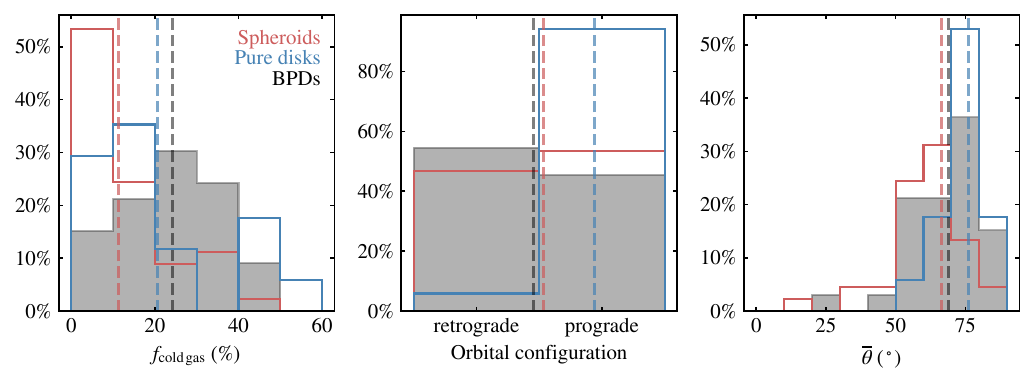}
\caption{Distributions of the properties of the most recent major mergers at $z<2$ experienced by BPDs, pure disks, and spheroids. From left to right, the panels show the distributions of cold gas fraction, orbital configuration, and mean collision angle. The gray filled histograms represent BPDs, while the red and blue solid-line histograms represent spheroids and pure disks, respectively. Vertical dashed lines indicate the mean values of each distribution. The most recent major mergers experienced by BPDs are typically characterized by high cold-gas fractions, high fraction of retrograde orbits, and low mean collision angles.
\label{fig:merger_prop}}
\end{figure*}

Figure \ref{fig:merger_prop} presents the distributions of the cold-gas fractions, retrograde merger fractions, and mean collision angles of the latest major mergers for the three galaxy populations. The black shaded histograms represent BPDs, while the red and blue solid lines show the distributions for spheroidal and pure-disk galaxies, respectively. The vertical dashed lines indicate the mean values of each distribution.

The mean cold-gas fraction of the most recent major mergers experienced by BPDs is 24.22\%, slightly higher than that of pure-disk galaxies (20.6\%) and exceeds that of spheroidal galaxies (11.35\%) at a significance level of $>3\sigma$ ($\sigma=2.835$). 
Although BPDs do not preferentially experience the most extremely gas-rich mergers, their merger gas fractions are concentrated within a relatively high and narrow range, with a 16th--84th percentile interval of 15.404\%--34.614\%, compared to the broader range of 6.578\%--40.772\% for pure-disk galaxies.

Regarding the orbital configuration, more than half of the most recent major mergers experienced by BPDs are retrograde, a fraction comparable to that of spheroidal galaxies. In contrast, almost all pure-disk galaxies experience prograde major mergers. 
The mean collision angles of the most recent major mergers are $69.03^\circ$, $76.05^\circ$, and $66.49^\circ$ for BPDs, pure-disk, and spheroidal galaxies, respectively. The mean collision angle of BPDs is lower than that of pure-disk galaxies at a significance level exceeding $2\sigma$ ($\sigma=3.43^\circ$), whereas the mean collision angles of BPDs and spheroidal galaxies are consistent within $1\sigma$ ($\sigma=3.781^\circ$).

Taken together, these results suggest that the major mergers experienced by BPDs are characterized by relatively high cold-gas fractions, a high fraction of retrograde encounters, and small mean collision angles.  
In retrograde mergers, the angular momentum introduced by the merging galaxy may partially counteract the ordered rotation of the main progenitor, leading to a reduction in stellar rotational support \citep{Martin_2018}. Meanwhile, the tangential orbital motion in spiral-in mergers can contribute to the ordered rotation of the remnant, whereas the predominantly radial motion in head-on mergers contributes little directly to the rotation of the remnant and is more likely to disrupt pre-existing ordered stellar motions, favoring the formation of dispersion-dominated components \citep{Zeng_2021,Zeng_2026}.
In contrast to the collisionless stellar component, gas can dissipate energy and subsequently settle into a rotationally supported disk. The relatively high cold-gas fractions of BPD-forming mergers may therefore help sustain post-merger star formation and facilitate disk regrowth \citep{Hopkins_2009,Sparre_2017,Peschken_2020}.
This combination of merger-driven bulge assembly and subsequent disk regrowth may therefore play an important role in shaping the present-day kinematic structures of BPDs.

\begin{figure*}
\includegraphics{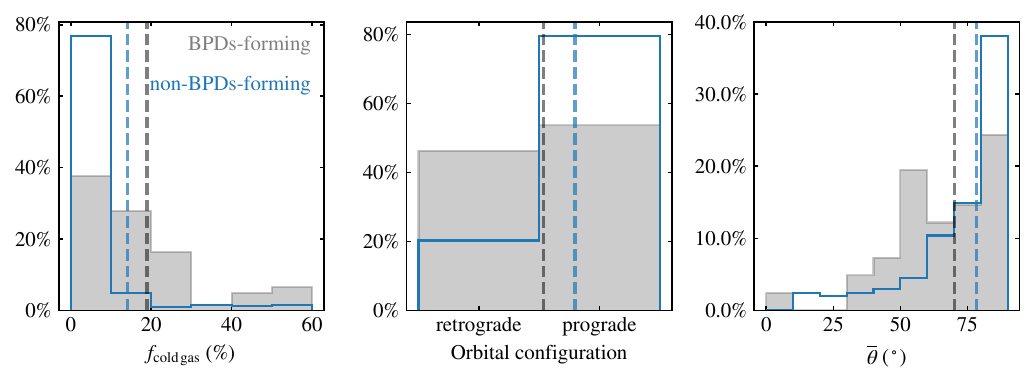}
\caption{Distributions of the properties of minor and mini mergers experienced by BPDs that do and do not induce morphological transformations. From left to right, the panels show the distributions of cold-gas fraction, orbital configuration, and mean collision angle. The gray filled histograms represent minor/mini mergers that contribute to the formation of BPD morphology, while the blue solid-line histograms represent those that do not. Vertical dashed lines indicate the mean values of each distribution. Overall, minor/mini mergers that contribute to the formation of BPDs exhibit similar characteristics to the most recent major mergers experienced by BPDs, tending to be gas-rich, more frequently retrograde, and associated with lower mean collision angles.
\label{fig:minor_merger}}
\end{figure*}

\subsubsection{Minor/mini mergers}\label{sec:minor_mergers}

While major-merger-driven BPDs generally form in association with their most recent major merger, BPDs formed through minor/mini-mergers typically experience multiple such mergers throughout their evolutionary histories, although only a subset of these events are associated with the development of their present-day morphology. We therefore distinguish between minor/mini mergers that contribute to BPD formation (hereafter BPD-forming mergers) and those that do not (non-BPD-forming mergers), and compare their physical properties. We consider all minor mergers and mini mergers with stellar mass ratios $\mu>1/30$ in this analysis, and  find no systematic difference in the distributions of mass ratios between the two groups. We then examine their cold gas fractions, orbital configurations, and collision angles, as shown in Figure \ref{fig:minor_merger}. The gray and blue distributions represent BPD-forming and non-BPD-forming mergers, respectively, with the vertical dashed lines indicating the mean values of each distribution.

BPD-forming mergers exhibit systematically different orbital properties from non-BPD-forming mergers. Their mean collision angle is $70.15^\circ$, smaller than that of non-BPD-forming mergers ($78.258^\circ$), with a difference exceeding the $2\sigma$ level ($\sigma=3.71^\circ$). In addition, approximately half of the BPD-forming mergers are retrograde, compared to only $\sim20\%$ of non-BPD-forming mergers. BPD-forming mergers also tend to have higher cold-gas fractions, with a mean value of 19\%, compared to 14\% for non-BPD-forming mergers.

These trends are consistent with those found for major mergers associated with BPD formation, which are also characterized by relatively high gas fractions, smaller collision angles, and a higher fraction of retrograde configurations. The similarities between major and minor mergers in our study are broadly consistent with the findings of \citet{Zeng_2026}, who identified the collision angle, cold gas fraction, and pre-merger morphology as the three key factors shaping post-merger morphology in both major and minor mergers, although their relative importance varies with galaxy mass and merger mass ratio. Although minor/mini mergers contribute relatively little stellar mass to bulge assembly, their dynamical perturbations may nevertheless be sufficient to disturb the kinematics of pre-existing stellar components, promoting the development of a dispersion-dominated inner component while allowing the outer disk to subsequently regrow.

\section{Discussion} \label{sec:discussion}
\subsection{Quenching scenario} \label{sec:quenching scenario}

\begin{figure*}
\includegraphics{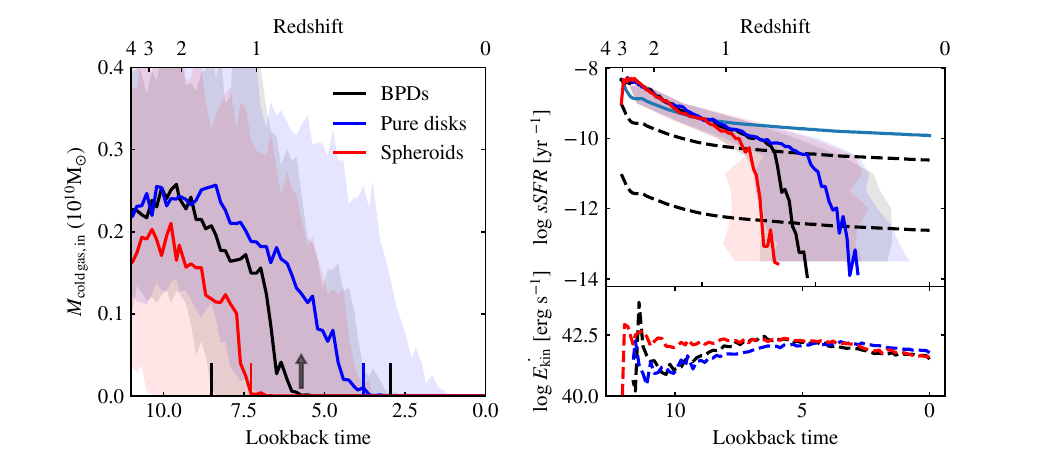}
\caption{The quenching process in BPDs, pure disks, and spheroids. The left panel shows the evolution of the cold gas mass within $R_{\rm split}$. The red, blue, and black solid lines represent the median values for BPDs, pure disks, and spheroids, respectively, with shaded regions indicating the 16th--84th percentile ranges. For BPDs, the red arrow marks the median epoch at which BH feedback becomes dominated by the kinetic mode, while the two red vertical lines indicate the corresponding 16th--84th percentile range. The median transition epochs for pure disks and spheroids are marked by the blue and black vertical lines, respectively. The upper-right panel shows the evolution of the specific star formation rate (sSFR), with the light-blue solid and black dashed curves indicating the locations of the star-forming main sequence and the green valley at each redshift, respectively. The lower-right panel shows the evolution of the kinetic energy ejection rate. These trends are consistent with a quenching scenario in which BH kinetic-mode feedback rapidly expels cold gas from the central regions of BPDs, leading to the suppression of star formation.
\label{fig:quenching}}
\end{figure*}

\begin{figure}
\includegraphics{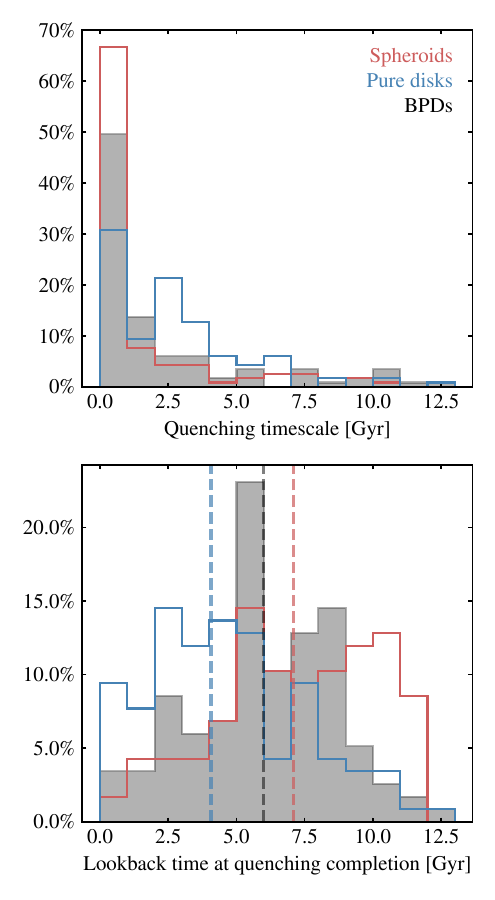}
\caption{Distributions of quenching timescales and quenching completion epochs for BPDs, pure disks, and spheroids. The upper and lower panels show the distributions of quenching timescales and the lookback times at which quenching is completed, respectively. The gray filled histograms represent BPDs, while the red and blue solid-line histograms represent spheroids and pure disks, respectively. The vertical dashed lines in the lower panel mark the median lookback time at which galaxies in each population complete quenching. Most BPDs complete quenching within 1 Gyr, with the majority having already completed quenching more than 6 Gyr ago.
\label{fig:quench_time}}
\end{figure}

Within the IllustrisTNG simulations, feedback from SMBHs, particularly kinetic-mode feedback, has been identified as the primary mechanism responsible for quenching massive central galaxies \citep[e.g.,][]{Weinberger_2018,Nelson_2018}. At low Eddington ratios, feedback switches to the kinetic mode, in which accumulated energy is injected through randomly oriented momentum kicks, driving powerful outflows. These outflows can both eject star-forming gas from galaxies and heat the surrounding halo gas, increasing its entropy and cooling time and thereby suppressing future gas accretion \citep{Zinger_2020}.  Since BPD galaxies host more prominent bulges than pure-disk galaxies, their SMBH growth and feedback histories may differ, motivating a closer examination of the role of BH feedback in quenching these systems.

Panel (a) of Figure \ref{fig:quenching} shows the evolution of the cold-gas mass within $R_{\rm split}$, with the red, black, and blue curves representing BPDs, spheroids, and pure-disk galaxies, respectively. The solid lines indicate the median values, while the shaded regions represent the 16th--84th percentiles. The red arrows mark the median epoch at which BH feedback in BPD galaxies transitions from the thermal to the kinetic mode, while the two red vertical lines indicate the 16th and 84th percentile epochs. The median epochs of this transition for pure disks and spheroids are shown as blue and black vertical solid lines. Panel (b) shows the evolution of the sSFR, and panel (c) presents the corresponding kinetic-mode energy injection rates.

In BPD galaxies, a substantial central cold-gas reservoir is maintained until a lookback time of approximately 7 Gyr. Around this epoch, BH feedback becomes kinetically dominated. The kinetic energy injection rate, shown in the lower-right panel, continues to increase for some time after the mode transition, reaching a maximum before gradually declining from approximately 6 Gyr ago. This evolution is followed by a rapid depletion of the central cold-gas reservoir in $\sim$1Gyr. Meanwhile, the sSFR drops rapidly, and these galaxies traverse the green valley within approximately 1 Gyr, reaching the quenched regime by a lookback time of roughly 5 Gyr. The cessation of star formation appears to coincide with the depletion of cold gas.

Spheroidal galaxies exhibit an evolutionary sequence similar to that of BPDs, in which the onset of kinetic-mode feedback is followed by a decline in the central cold-gas reservoir and simultaneous suppression of star formation. In contrast, pure-disk galaxies already exhibit a obvious decline in their central cold-gas reservoirs before BH feedback transitions to the kinetic mode, suggesting that gas depletion in these systems begins during the thermal-mode phase. This indicates that the relative importance of different feedback modes in regulating gas depletion and quenching may differ among galaxy populations.

Figure \ref{fig:quench_time} quantifies these differences, where the quenching timescales and time completing quenching for BPD, pure disks and spheroids are illustrated by gray, blue and red histograms. Approximately 50\% of BPD galaxies complete their transition through the green valley within 1 Gyr, compared to $\sim$65\% of spheroidal galaxies and $\sim$30\% of pure-disk galaxies. The corresponding median (mean) quenching timescales are 0.46 (1.32), 0.25 (1.01), and 2.32 (2.50) Gyr for BPDs, spheroids, and pure-disk galaxies, respectively. This morphological dependence is qualitatively consistent with the observational results of \citet{Schawinski_2014}, who found that early-type galaxies undergo rapid quenching, with exponential SFR decline timescales shorter than approximately 250 Myr, whereas late-type galaxies exhibit more gradual declines, with timescales longer than 1 Gyr. This difference is broadly consistent with the expectation that ejective processes can lead to rapid quenching, whereas preventative processes may suppress gas replenishment over longer timescales. In our sample, the earlier onset and stronger activity of BH kinetic-mode feedback in BPD and spheroidal galaxies are broadly consistent with this picture.

The three populations also differ in the epochs at which they become quenched, with mean quenching lookback times of 6.12 Gyr for BPD galaxies, 7.31 Gyr for spheroidal galaxies, and 4.66 Gyr for pure-disk galaxies. The earlier quenching of spheroids and BPDs is consistent with their earlier onset of BH kinetic-mode feedback. One possible route to earlier BH growth is merger-induced gas inflow, in which gravitational torques during gas-rich mergers can drive gas toward the central regions of galaxies, potentially enhancing SMBH accretion \citep{Hopkins_2006,Hopkins_2010}. Since kinetic mode feedback is preferentially associated with more massive BHs, merger-assisted BH growth may promote an earlier transition to this mode once the enhanced accretion subsides. Taken together, these results suggest that both the timing and duration of quenching depend on galaxy morphology, potentially reflecting differences in BH growth histories and feedback activities.

Nevertheless, these comparisons should be interpreted qualitatively, given the differences in morphological classifications, sample selections, and definitions of quenching timescales among our study and previous observational and simulation-based studies.

\subsection{The evolutionary pathways of BPD galaxies}

\begin{figure*}
\includegraphics{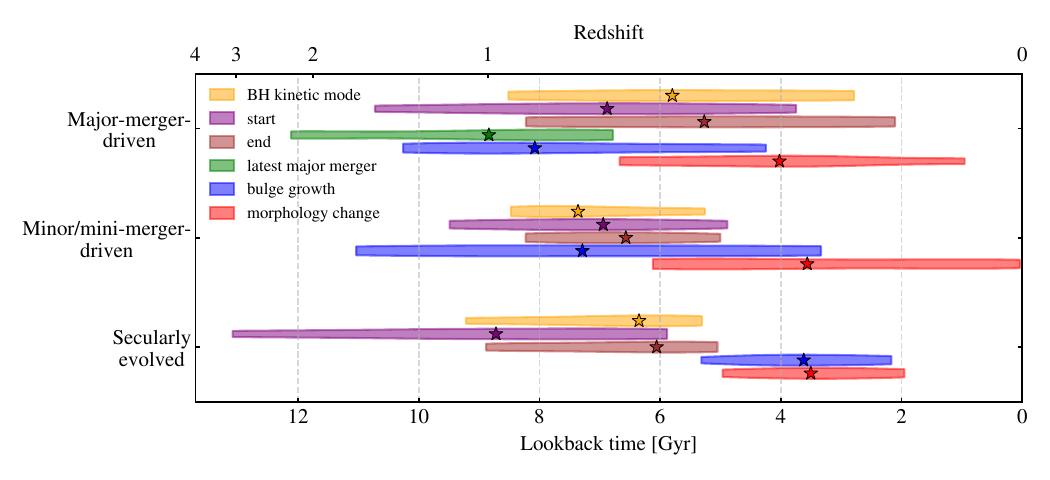}
\caption{Distributions of the lookback times of key evolutionary events for BPDs formed through three different channels: major-merger-driven, minor/mini-merger-driven, and secularly evolved. The colored horizontal bars indicate the 16th--84th percentile ranges of the lookback times of different evolutionary events, with star symbols marking their median values. The colors denote the onset of BH kinetic-mode-dominated feedback (orange), the beginning (purple) and end (brown) of the galaxy's passage through the green valley, bulge growth (blue), and the morphological transformation into a BPD (red). The epoch of the most recent major merger is additionally shown in green for the major-merger-driven population. The vertical thickness of each bar encodes the relative fraction of galaxies associated with the corresponding epoch.
\label{fig:timescale}}
\end{figure*}

Figure \ref{fig:timescale} summarizes the characteristic epochs associated with the different evolutionary pathways of BPDs, including the transition to BH kinetic-mode feedback, the green-valley transition, and merger events. We also identify two epochs characterizing the development of their present-day kinematic structures: the bulge-growth time, $t_{\rm bulge}$, defined as the first epoch when $f_{\rm circ,in}>0.4$ and remains above this threshold until $z=0$, and the morphology-formation time, $t_{\rm morph}$, when both $f_{\rm circ,in}>0.4$ and $f_{\rm circ,out}<0.25$ are simultaneously satisfied and maintained until $z=0$. The horizontal bars indicate the 16th--84th percentile ranges, with stars marking the median epochs; their vertical thickness represents the fraction of galaxies within each time interval.

For major-merger-driven BPDs, bulge growth closely coincides with the most recent major merger, both occurring at a median lookback time of approximately 8.4 Gyr. In contrast, the morphology-formation epoch occurs considerably later, at approximately 4 Gyr ago. This suggests that major mergers rapidly build the bulge, whereas the regrowth of disks takes longer. Although simulations have shown that stellar disks can regrow within 1–2 Gyr after major mergers given sufficient gas supply \citep{Sparre_2017}, the longer interval in our analysis may reflect our use of kinematic criteria to identify morphology formation. This picture is broadly consistent with the younger outer stellar populations and residual star formation observed in massive red spirals \citep{Cui_2024}.

For minor-merger-assisted BPDs, bulge growth spans a broad range of lookback times (3--11 Gyr), reflecting its association with minor mergers satisfying the gas fraction and orbital criteria discussed in Section \ref{sec:minor_mergers}, rather than necessarily with the most recent minor merger. Similar to the major-merger pathway, morphology formation generally occurs later than bulge growth, indicating a more prolonged development of their disk structures.

In secularly evolved BPDs, bulge formation and the establishment of the present-day kinematic structure occur at approximately the same epoch, around 3.7 Gyr ago, suggesting that the bulge develops within an already established disk. Such bulge growth may be driven by internal processes, including bar-driven gas inflows and disk instabilities \citep{Kormendy_2004}.

Taken together, these different evolutionary pathways suggest that BPDs represent a heterogeneous population, whose formation histories may help explain the diversity of observed red spiral and S0 galaxies. Observational studies have shown that massive red spirals generally exhibit prominent bulges, high central stellar mass surface densities, old stellar populations, and evidence for rapid stellar mass assembly, resembling early-type galaxies in several respects \citep{Hao_2019,Guo_2020,Zhou_2021,Cui_2024}. Our results suggest that some of these similarities may arise from comparable bulge assembly processes driven by mergers, while differences in post-merger gas supply and subsequent star formation may lead to distinct outer stellar structures. In particular, the delayed buildup of the outer stellar disk relative to the assembly of the bulge provides a possible explanation for the younger outer stellar populations and residual star formation observed in some massive red spirals \citep{Cui_2024}. Meanwhile, the high bar fraction observed among red spirals suggests that internal processes may also contribute to their structural evolution \citep{Masters_2010}, in qualitative agreement with the secular formation pathway identified in our simulations.

Similar evolutionary pathways have been proposed for S0 galaxies, with both observational and numerical studies suggesting a merger origin for those with relatively low stellar rotational support \citep{Querejeta_2015,Coccato_2020,Deeley_2020}. In this context, our results illustrate how both major and minor/mini mergers can promote the development of a prominent dispersion-dominated inner component while allowing an extended stellar disk to subsequently regrow. Other S0 galaxies, however, may originate from the fading of spiral galaxies following gas removal or exhaustion, without substantial merger-driven morphological transformation \citep{Rizzo_2018,Deeley_2020,Deeley_2021}.

Interestingly, \citet{Cui_2024} found that massive red spirals and S0 galaxies exhibit similar radial profiles of stellar population properties and $V/\sigma$. In addition, \citet{Deeley_2021} showed that some merger-driven S0 galaxies in IllustrisTNG pass through a red spiral phase before losing their spiral features. These findings suggest that at least a subset of red spirals and S0 galaxies may share similar structural assembly histories, with their observed morphological differences partly reflecting different stages of subsequent evolution. Although our kinematically selected BPDs cannot be directly identified with either observed population, their diverse formation histories provide a physical framework for interpreting the structural, stellar population, and kinematic properties of these galaxies.

Finally, in major-merger-driven BPDs, the median epoch of the most recent major merger is approximately 8.4 Gyr ago, whereas the transition to BH kinetic-mode feedback occurs around 5.8 Gyr ago. This suggests that major mergers do not necessarily directly trigger the transition. This is consistent with studies showing that mergers are neither necessary nor sufficient for quenching in IllustrisTNG, where secular gas accretion plays an important role in SMBH growth and galaxy quenching \citep{Weinberger_2018,Casimiro_2026}. Nevertheless, mergers may still indirectly influence subsequent BH feedback by redistributing gas and modifying the gas supply to the central BH. Indeed, post-merger galaxies in IllustrisTNG exhibit enhanced BH accretion rates \citep{Byrne-Mamahit_2023}, which could affect the subsequent strength of kinetic feedback and the timing of quenching.

\section{Conclusions}
\label{sec:conclusions}
To investigate the formation of disk galaxies with prominent bulges (BPDs) and their subsequent quenching processes, we analyze their evolution in the IllustrisTNG TNG100-1 simulation. We identify BPDs by separately characterizing the stellar kinematics within and outside a characteristic radius, $R_{\rm split}=r_{1/2,0}$, using $f_\epsilon$ as a proxy for the fraction of dispersion-dominated stellar mass. We identify 117 BPDs at $z=0$ and select pure-disk and spheroidal galaxies as comparison samples. By tracing their stellar assembly and merger histories along their main progenitor branches, we investigate the physical processes responsible for their present-day kinematic structures and quenching. Our main conclusions are summarized as follows.

\begin{enumerate}

\item We identify three main evolutionary pathways leading to the formation of BPDs: 53 galaxies form through major mergers, 34 through minor/mini mergers, and the remaining 30 through secular evolution. In major merger-driven BPDs, the latest major merger contributes directly to the bulge stellar mass, driving rapid bulge growth, followed by the gradual regrowth of the stellar disk. In minor/mini merger-triggered BPDs, these mergers make little direct contribution to the bulge mass. Instead, a subset of them induce significant gravitational perturbations that promote the buildup of an inner dispersion-dominated component, followed by disk regrowth. In contrast, secularly evolved BPDs develop through the gradual buildup of an inner dispersion-dominated component within an already established rotationally supported stellar disk.

\item The mergers associated with BPD formation exhibit distinct orbital and gas properties. Major mergers experienced by BPDs are characterized by relatively high cold gas fractions, high fractions of retrograde encounters, and small mean collision angles. Minor/mini mergers that contribute to BPD formation also exhibit smaller collision angles, higher retrograde fractions, and relatively higher cold gas fractions than those that do not induce significant kinematic changes. These results suggest that merger orbital configurations play an important role in promoting bulge formation, while the relatively high gas content may allow the disk to regrow through the subsequent star formation.

\item The quenching of BPDs is closely associated with the transition of SMBH feedback into the kinetic mode. Following this transition, the central cold-gas reservoir within approximately one half-mass radius is rapidly depleted, and the galaxies simultaneously traverse the green valley. The quenching timescales also depend on their evolutionary pathways: merger-driven BPDs generally undergo relatively rapid quenching, typically within approximately 1 Gyr, whereas secularly evolved BPDs exhibit more prolonged transitions, generally lasting longer than 2 Gyr. These results suggest that the processes responsible for bulge formation are closely linked to the regulation of the central gas reservoir and the subsequent quenching of BPDs.

\end{enumerate}

The diverse formation histories of BPDs identified in our simulations may help explain the diversity of observed red spiral and S0 galaxies. In particular, merger-driven bulge assembly followed by the gradual buildup of an outer stellar disk provides a possible explanation for the coexistence of prominent bulges, old central stellar populations, and relatively younger outer stellar components observed in some of these galaxies. Together with the secular formation pathway, our results provide a potential physical framework for understanding the evolution of observed red spiral galaxies and S0 systems.

\begin{acknowledgments}

This work is supported by the National Natural Science Foundation of China (No. 12192222，12192220, 12121003， and 12533003)，and National SKA Program of China No. 2025SKA0150100. QSGU also acknowledges the science research grants from the China Manned Space Project with NO. CMS-CSST-2025-A07.
MBao acknowledges the National Natural Science Foundation of China, NSFC grant No. 12673013.
LW acknowledges support from the National SKA Program of China (No. 2022SKA0110201), and CAS Project
for Young Scientists in Basic Research No. YSBR-062.

We thank the IllustrisTNG Collaboration for making their simulation data publicly available.
The IllustrisTNG simulations were undertaken with compute time awarded by the Gauss Centre for Supercomputing (GCS) under GCS Large-Scale Projects GCS-ILLU and GCS-DWAR on the GCS share of the supercomputer Hazel Hen at the High Performance Computing Center Stuttgart (HLRS), as well as on the machines of the Max Planck Computing and Data Facility (MPCDF) in Garching, Germany.
\end{acknowledgments}

\software{NumPy \citep{numpy},
          Matplotlib \citep{matplotlib},
          SciPy \citep{scipy},
          Astropy \citep{astropy}}




\bibliography{tng}{}
\bibliographystyle{aasjournal}



\end{CJK*}
\end{document}